\documentclass[11pt]{article}
\usepackage[margin=1in]{geometry}
\usepackage[T1]{fontenc}
\usepackage{lmodern}
\usepackage{microtype}

\usepackage[utf8]{inputenc}
\usepackage{graphicx}
\usepackage{longtable}
\usepackage{wrapfig}
\usepackage{rotating}
\usepackage[normalem]{ulem}
\usepackage{amsmath}
\usepackage{amssymb}
\usepackage{capt-of}
\usepackage{hyperref}

\usepackage{amsthm}

\theoremstyle{plain}
\newtheorem{theorem}{Theorem}
\newtheorem{lemma}[theorem]{Lemma}
\newtheorem{proposition}[theorem]{Proposition}

\theoremstyle{definition}

\theoremstyle{remark}

\makeatletter
\AddToHook{env/enumerate/before}{\let\preprint@savedHref\@currentHref}
\AddToHook{env/enumerate/after}{\global\let\@currentHref\preprint@savedHref}
\makeatother

\author{Sebastian Theiler and Yiannis Kantaros\\[1ex]
\small Department of Electrical and Systems Engineering, McKelvey School of Engineering\\
\small Washington University in St.~Louis, St.~Louis, MO 63130, USA\\
\small\texttt{\{s.k.theiler, ioannisk\}@wustl.edu}}

\date{\today}
\title{Pick Two: Soundness, Depth, and Contraction in Learned Hamilton--Jacobi Safety Values}
\hypersetup{
 pdfauthor={Sebastian Theiler, Yiannis Kantaros},
 pdftitle={Pick Two: Soundness, Depth, and Contraction in Learned Hamilton--Jacobi Safety Values},
 pdfkeywords={},
 pdfsubject={},
 pdfcreator={},
 pdflang={English}}
\begin{document}

\maketitle
\begin{abstract}
Learned Hamilton--Jacobi (HJ) safety values are increasingly used as safety filters for autonomous systems. To learn these safety values via temporal differences, the safety backup is discounted. We show that discounting these backups forces a trade-off between falsely certifying states that fail in the distant future and being zero on every certified state, thus lacking a gradient to steer a safety filter. Further, we represent most safety values as the least solutions of the same inequality, the discounted safety Bellman inequality, and show they differ only in a running payoff. This payoff is collected in an optimal stopping problem when the episode ends before inspection, and its sign gives conditions for the safety value to be sound, complete, or have depth on the safe set. We also show that for any value that is the fixed point of a stationary \(\gamma\)-contraction, two states whose trajectories have identical safety margins for \(T\) steps can be separated by more than \(\delta\) only if \(T \ln(1/\gamma) < \ln(R/\delta)\), where \(R\) bounds the range of the values. We formalize our results as a trilemma: a value can have at most two of soundness on every system, depth on the safe set, and a stationary contractive backup. We interpret existing methods through the trilemma by identifying the property each loses or how it can circumvent the trilemma by dropping a hypothesis.
\end{abstract}
\section{Introduction}
\label{sec:org8d8041c}
Hamilton--Jacobi (HJ) reachability analysis can be used to compute the set of states from which a system with known dynamics can avoid failure \cite{bansal2017hamilton,margellos2011hamilton,fisac2015reach,fisac2019bridging,hsu2024safety}. A safety margin \(h\) is defined to be positive exactly on the failure set\footnote{Several methods \cite{nakamura2025train,hsu2023isaacs,fisac2019bridging} use a safety margin that is non-negative exactly outside the failure set. This is equivalent under \(g = -h\), swapping every supremum with an infimum, and flipping every inequality between values.}. The value function \(V(x)\) is the worst safety, that is, the greatest \(h\), ever reached from \(x\) along the trajectory of the optimal policy, and the safe set is the set of all states where \(V\) is non-positive. On the safe set, the magnitude of \(V\) indicates how close the trajectory comes to failure, ranking how safe each state is. When used in safety filtering, the value determines when, and to what extent, the nominal policy should be overridden \cite{hsu2024safety}. Grid-based value function solvers scale exponentially with the dimension of the state, which may make them prohibitively expensive \cite{bansal2017hamilton}. To circumvent this, the value may be learned by minimizing the residual of the HJ partial differential equation \cite{bansal2021deepreach} or by temporal-difference (TD) learning \cite{fisac2019bridging}.

The undiscounted safety backup \(V(x) = \max\{h(x), \min_u V(f(x,u))\}\) is non-contractive, rendering it generally unsuitable for TD learning. Fisac et al. make it a \(\gamma\)-contraction by discounting it at a rate \(0 \le \gamma < 1\) \cite{fisac2019bridging}.

\[V(x)\ = \max\Big\{\,h(x),\ (1-\gamma)\,h(x) + \gamma\,\min_u V\big(f(x,u)\big)\Big\}.\]

However, the fixed point of the discounted backup is not the safety value, so Fisac et al. anneal \(\gamma\) toward one to effectively extend the time horizon and asymptotically recover the solution of the undiscounted safety problem \cite{fisac2019bridging}. The horizon is finite for any fixed discount, yet using this value as a control barrier function (CBF) requires an infinite horizon. Ganai, Gao, and Herbert observe this tension in a survey, where they report that the control barrier-value function (CBVF) needs \(\gamma \ge 1\) but learning the value function online via Bellman recursion requires \(0 \le \gamma < 1\). They conclude that the lack of any \(\gamma\) satisfying both requirements makes learning a CBF online with HJ reachability estimation an open challenge \cite{ganai2024hamilton}.

Several works instead use \(V(x) = \max\{h(x), \gamma \min_u V(f(x,u))\}\), whose backup is a \(\gamma\)-contraction, but, unlike the backup from Fisac et al., it can detect failures at an unbounded horizon \cite{xue2022differential,chenevert2026deep,elhajj2026reachability}. However, this value is zero on the entire safe set. Choi et al. regard it as unusable as a CBF, since it provides no gradient on the safe set \cite{choi2023forward}. Chenevert et al. also find the value to be flat and conclude it is unsuitable as the target function in a reach-avoid problem \cite{chenevert2026deep}.

Existing methods either accept the tension between unsoundness and flatness, or work around it in their particular construction. Examples of this include using additional knowledge, giving up the contraction, or assuming that every doomed state fails within a bounded horizon \cite{hsu2021safety,choi2021robust,tan2023value}. Li, Gong, and Herbert note that in reach-avoid certification, the discount has only a numerical role \cite{li2026solving}. When the value must have depth, we show that the discount is semantic and that these workarounds are forced. Our contributions are as follows.

\begin{enumerate}
\item Most discounted safety values in the literature are least solutions of the Discounted Safety Bellman Inequality (DSBI) \eqref{eq:dsbi} and are differentiated by their choice of running payoff (Table \ref{tab:org0372094}). Each least solution is the value of a corresponding optimal stopping problem in which the running payoff is collected if the episode ends, with probability \(1-\gamma\) at each transition, before inspection (Proposition \ref{org3efad38}). From the sign of the running payoff, we obtain conditions under which the value is sound, complete, or flat (Lemma \ref{orge706945}).
\item We show that any value that is the fixed point of a stationary \(\gamma\)-contraction whose only inputs are the current safety margin \(h(x)\) and the successor's value \(V(f(x))\) cannot distinguish two states with trajectories that have identical safety margins for \(T\) steps by more than \(\delta\) unless \(T\ln(1/\gamma) < \ln(R/\delta)\), where \(R\) bounds the range of values (Theorem \ref{orgf8b7c87}).
\item Therefore, a value can have at most two of: soundness on every system, depth, and a stationary contractive backup (Theorem \ref{orga4b7968}). We classify existing methods by whether they accept the consequences of Theorem \ref{orga4b7968} or circumvent it by dropping one of its hypotheses.
\end{enumerate}
\section{Setting}
\label{sec:orgc9ab440}
A \emph{system} is a state space \(X\), deterministic dynamics \(f : X \to X\), and a bounded \emph{safety margin} \(h : X \to [h_{\min}, h_{\max}]\) with \(h_{\min} \le 0 < h_{\max}\). We say \(x\) is in the \emph{failure set} if \(h(x) > 0\). We fix the policy, so the system is autonomous. Autonomous systems are a special case of controlled ones, so an impossibility on autonomous systems also holds for controlled systems. Let \(x_k = f^k(x)\) denote the state \(k\) steps after \(x\), so that \(x_0 = x\). The \emph{chain} with safety margins \(\ell_0, \ell_1, \ldots \in [h_{\min}, h_{\max}]\) is the system with states \(s_0, s_1, \ldots\), dynamics \(f(s_k) = s_{k+1}\), and \(h(s_k) = \ell_k\).

The undiscounted safety value of a state is the worst safety margin the trajectory from that state will ever reach.

\begin{equation}
\label{eq:undiscounted-safety-value}
V_1(x) \;=\; \sup_{k \ge 0} h(x_k).
\end{equation}

The \emph{safe set} is \(\Omega = \{V_1 \le 0\}\), and the \emph{doomed set} is \(D = \{h \le 0\} \setminus \Omega\), that is, the set of states that have not failed yet but will.

A value \(V : X \to \mathbb{R}\) \emph{certifies} the states in \(\{V \le 0\}\). It is (i) \emph{sound} if every certified state is safe, \(\{V \le 0\} \subseteq \Omega\); (ii) \emph{complete} if every safe state is certified, \(\Omega \subseteq \{V \le 0\}\); and (iii) \emph{exact} if it is both. We say \(V\) has \emph{depth} \(\delta > 0\) at \(x\) if \(V(x) = -\delta\).
\section{The Discounted Safety Bellman Inequality}
\label{sec:orgc22641a}

Most discounted safety values in the literature are solutions of the inequality\footnote{With a controller choosing an action \(u\), the dynamics are \(f(x, u)\) and \(V(f(x))\) in \eqref{eq:dsbi} becomes \(\min_u V(f(x,u))\).}
\begin{equation}
\label{eq:dsbi}
V(x)\ \ge\ \max\Big\{\,h(x),\ (1-\gamma)\,c(x) + \gamma\,V\big(f(x)\big)\Big\},
\end{equation}

where the \emph{running payoff} \(c : X \rightarrow \mathbb{R}\) is bounded. We refer to \eqref{eq:dsbi} as the Discounted Safety Bellman Inequality (DSBI) and note that methods in the literature mostly differ in their choice of running payoff. For \(\gamma=1\), the running payoff drops out, and \eqref{eq:dsbi} has many solutions, the least of which is \eqref{eq:undiscounted-safety-value}. For \(\gamma<1\), the successor value \(V(f(x))\) is weighted by \(\gamma\) and the running payoff by the remaining \(1-\gamma\).

In Table \ref{tab:org0372094}, we classify the literature's common safety values as solutions of the DSBI and list their running payoff and the property that each gives up by Theorem \ref{orga4b7968}.

\begin{table}[htbp]
\caption{\label{tab:org0372094}Safety values in the literature as solutions of the DSBI. These solutions give up a property by Theorem \ref{orga4b7968}. Here \(L \ge -h_{\min}\) is a constant and \(0 < \kappa < 1\) is the barrier decay rate.}
\centering
\begin{tabular}{l l p{0.45\textwidth} l}
running payoff \(c\) & \(\gamma\) & examples & gives up\\
\hline
\(h\) & \(<1\) & \cite{fisac2019bridging,yu2022reachability,seo2025uncertainty,hsu2023isaacs} & soundness\\
\(-L\) & \(<1\) & \cite{akametalu2024minimum} & soundness\\
\(0\) & \(<1\) & \cite{xue2018robust,xue2019robust,xue2022differential,chenevert2026deep,elhajj2026reachability} & depth\\
any & \(1\) & Undiscounted reachability & contraction\\
\(0\) & \(1/(1-\kappa)\) & Discrete-time CBFs \cite{agrawal2017discrete} & contraction\\
\end{tabular}
\end{table}

A bounded function \(B : X \rightarrow \mathbb{R}\) satisfying \eqref{eq:dsbi} at every state is a \emph{certificate}. If \(B(x) \ge B'(x)\) for all \(x \in X\), then \(\{B \le 0\} \subseteq \{B' \le 0\}\). Hence, the least certificate certifies every state that any certificate certifies. We call the least certificate the \emph{safety value}.

To obtain the least certificate, define the backup \(\mathcal{T}\) as the right side of \eqref{eq:dsbi}

\begin{equation}
\label{eq:bellman-operator}
(\mathcal{T}V)(x) = \max\{h(x),\ (1-\gamma)c(x) + \gamma V(f(x))\},
\end{equation}

so \eqref{eq:dsbi} reads \(V \ge \mathcal{T} V\).

\begin{theorem}[the value is the least certificate]
Let \(0 < \gamma < 1\). Then \(\mathcal{T}\) has a unique bounded fixed point \(V\), which is a certificate, and \(V \le B\) at every state for every certificate \(B\).
\label{org0d007da}
\end{theorem}

\begin{proof}
We first show that \(\mathcal{T}\) is a contraction. For any numbers \(a, b, b'\), \(|\max\{a, b\} - \max\{a, b'\}| \le |b - b'|\). With \(a = h(x)\), we obtain for bounded \(U\) and \(W\) that
\[|(\mathcal{T}U)(x) - (\mathcal{T}W)(x)| \;\le\; \gamma\,|U(f(x)) - W(f(x))| \;\le\; \gamma\,\|U - W\|_\infty, \]
that is, \(\mathcal{T}\) is a \(\gamma\)-contraction in the sup norm. Then, by Banach's fixed-point theorem, \(\mathcal{T}\) has a unique bounded fixed point \(V\), and \(\mathcal{T}^nB \to V\) uniformly for every bounded \(B\). Note that \(V\) is a certificate, since \(V = \mathcal{T}V\) satisfies \eqref{eq:dsbi} with equality.

Further, \(\mathcal{T}\) is monotone. If \(U \le W\) at every state, then \(U(f(x)) \le W(f(x))\), and since \(\gamma > 0\), \((1-\gamma)c(x) + \gamma U(f(x)) \le (1-\gamma)c(x) + \gamma W(f(x))\). Taking the maximum with the common term \(h(x)\) gives \(\mathcal{T}U \le \mathcal{T}W\).

Now let \(B\) be any certificate, that is, \(B \ge \mathcal{T}B\) at every state. By monotonicity of \(\mathcal{T}\), we get
\[
B \;\ge\; \mathcal{T}B \;\ge\; \mathcal{T}^2B \;\ge\; \cdots \;\ge\; \mathcal{T}^nB \quad\text{for every } n.
\]
Since \(\mathcal{T}^nB\) converges to \(V\) as \(n \to \infty\), \(B \ge V\) at every state.
\end{proof}
\section{Optimal Stopping and the Running Payoff}
\label{sec:orgda055bc}
We interpret the running payoff as a payoff in the following stopping problem. A stopper chooses a time \(\tau\) in the trajectory \(x_0,x_1,x_2, \ldots\), where \(x_{k+1} = f(x_k)\), at which to check the safety margin \(h\). They may also elect never to inspect the safety margin. Independently, the episode ends at each step with probability \(1-\gamma\). If the episode ends early, at some step \(N < \tau\), the payoff is the running payoff \(c(x_N)\); if the episode instead survives to the chosen time \(\tau\), the payoff is \(h(x_{\tau})\).

Since the episode ends at \(x_k\) with probability \((1-\gamma)\gamma^k\) and is still running at \(\tau\) with probability \(\gamma^{\tau}\), the \emph{expected total payoff} of inspecting at \(\tau\) is

\[J_\tau(x) = \sum_{k<\tau} (1-\gamma)\gamma^k c(x_k) + \gamma^\tau h(x_\tau). \]

The sum is the expected running payoff collected before the inspection. We denote it by \(C_{\tau}(x)\) so that \(J_{\tau}(x) = C_{\tau}(x) + \gamma^{\tau} h(x_{\tau})\). If the stopper chooses never to check the safety margin, only running payoffs are collected, and \(J_{\infty}(x) = C_{\infty}(x)\).

\begin{proposition}[stopping form]
Let \(0 < \gamma < 1\). The fixed point \(V\) of Theorem \ref{org0d007da} is the value of the stopping problem
\[V(x) = \sup_{ \tau \in \{0,1, \ldots, \infty \} } J_\tau(x).\]
\label{org3efad38}
\end{proposition}

\begin{proof}
The fixed-point equation at \(x\) is
\[
V(x) \;=\; \max\big\{h(x),\ (1-\gamma)c(x) + \gamma V(x_1)\big\} \;=\; \max\big\{J_0(x),\ C_1(x) + \gamma V(x_1)\big\},
\]
since \(J_0(x) = h(x)\) and \(C_1(x) = (1-\gamma)c(x)\). Replace \(V(x_1)\) by the right side of the same equation at \(x_1\) and move the factor \(\gamma\) and the constant \(C_1(x)\) inside the maximum, which is valid since \(\gamma > 0\). We obtain the two new terms \(C_1(x) + \gamma h(x_1) = J_1(x)\) and \(C_1(x) + \gamma(1-\gamma)c(x_1) + \gamma^2V(x_2) = C_2(x) + \gamma^2V(x_2)\). Thus, \(V(x) = \max\{J_0(x),\ J_1(x),\ C_2(x) + \gamma^2V(x_2)\}\). After \(T-1\) substitutions,
\[
V(x) \;=\; \max\Big\{J_0(x),\ \dots,\ J_{T-1}(x),\ C_T(x) + \gamma^T V(x_T)\Big\}.
\]
As \(T \to \infty\), the maximum over \(J_0, \dots, J_{T-1}\) increases to the supremum of \(J_\tau\) over finite \(\tau\). In the last term, \(\gamma^T V(x_T) \to 0\) since \(V\) is bounded, and \(C_T(x) \to C_\infty(x) = J_\infty(x)\). Therefore \(V(x) = \sup_\tau J_\tau(x)\) over \(\tau \in \{0, 1, \dots, \infty\}\).
\end{proof}

Proposition \ref{org3efad38} is an instance of the classical optimal stopping problem with a running payoff \cite{peskir2006optimal,tsitsiklis1999optimal}. The stopping form demonstrates the effect of the running payoff. If the current state is doomed, the stopper can wait for the failure and collect a positive safety margin there if the episode has not ended. For \(V\) to certify this state anyway, the expected total payoff must be non-positive, which requires the running payoff to be negative at some point before the failure. On the other hand, if the current state is safe, the stopper can never achieve a positive payoff by waiting for a positive safety margin from a failure. The expected total payoff can only be pushed above zero by positive running payoffs. We formalize the above observations as conditions on the sign of \(c\) in Lemma \ref{orge706945}.

\begin{lemma}[sign of the running payoff]
Let \(V\) be the fixed point of Theorem \ref{org0d007da}.
\begin{enumerate}
\item If \(c \le 0\) on \(\Omega\), then \(V \le 0\) on \(\Omega\), so the value is complete.
\item If \(c \ge 0\) on \(D\), then \(V > 0\) outside \(\Omega\), so the value is sound.
\item If \(c \ge 0\) on \(\Omega\), then \(V \ge 0\) on \(\Omega\), so no safe state has depth.
\end{enumerate}
\label{orge706945}
\end{lemma}

\begin{proof}
By Proposition \ref{org3efad38}, \(V(x) = \sup_\tau J_\tau(x)\), where \(J_\tau(x) = C_\tau(x) + \gamma^\tau h(x_\tau)\) for finite \(\tau\) and \(J_\infty(x) = C_\infty(x)\).

\emph{1.} Suppose \(c \le 0\) on \(\Omega\), and let \(x \in \Omega\). Note that every \(x_k\) on the trajectory from \(x\) is also in \(\Omega\), since \(V_1(x_k) = \sup_{j \ge k} h(x_j) \le V_1(x) \le 0\). So \(h(x_k) \le 0\) for every \(k\) and \(c(x_k) \le 0\) by supposition. Then \(C_\tau(x) \le 0\) as a sum of non-positive terms, and \(\gamma^\tau h(x_\tau) \le 0\), so that \(J_\tau(x) \le 0\) for every \(\tau\), finite or infinite. Hence \(V(x) = \sup_\tau J_\tau(x) \le 0\).

\emph{2.} Suppose \(c \ge 0\) on \(D\), and let \(x \notin \Omega\). Since \(V_1(x) > 0\), there is a step \(k\) with \(h(x_k) > 0\), and we take \(k\) to be the first such step. For each \(j < k\), we have \(h(x_j) \le 0\) by the definition of \(k\), and \(x_j \notin \Omega\) since the trajectory from \(x_j\) reaches \(x_k\). Thus \(x_j \in D\), and so \(c(x_j) \ge 0\) by supposition. Hence \(C_k(x) \ge 0\), so that
\[
V(x) \;\ge\; J_k(x) \;=\; C_k(x) + \gamma^k h(x_k) \;\ge\; \gamma^k h(x_k) \;>\; 0 .
\]
So \(V\) certifies no state outside \(\Omega\).

\emph{3.} Suppose \(c \ge 0\) on \(\Omega\), and let \(x \in \Omega\). By the argument in item 1, \(x_k \in \Omega\) and hence \(c(x_k) \ge 0\) for every \(k\). Then never inspecting pays \(J_\infty(x) = C_\infty(x) \ge 0\), and thus \(V(x) \ge J_\infty(x) \ge 0\).
\end{proof}

Any running payoff that is never positive satisfies the condition \(c \le 0\) on \(\Omega\). However, it is difficult to satisfy the condition \(c \ge 0\) on \(D\), because \(D\) is unknown until the value is computed. Without knowing \(D\), only a running payoff that is non-negative on every state that might be doomed can guarantee \(c \ge 0\) on \(D\). Yet setting \(c \ge 0\) on all of \(\{h \le 0\}\) forces \(c \ge 0\) on \(\Omega\), eliminating depth by item 3 of Lemma \ref{orge706945}. We show this trade-off holds for any stationary contractive backup, not just the DSBI.
\section{The Separation Horizon}
\label{sec:org7668ece}
TD learning fits \(V\) by repeatedly moving \(V(x)\) toward a target. In the case of the DSBI, this target is \((\mathcal{T} V)(x)\) from \eqref{eq:bellman-operator}. Convergence of TD learning is usually proven under the assumption that \(\mathcal{T}\) is a contraction, which holds for \(\gamma<1\) by Theorem \ref{org0d007da}. Following the constructions that appear in Table \ref{tab:org0372094}, we assume that the running payoff is a function of only the safety margin. That is, \(c(x) = \bar{c}(h(x))\), so \(\mathcal{T}\) uses only \(h(x)\) and \(V(f(x))\). Other running payoffs incorporate additional knowledge, such as whether \(x\) is known a priori to be safe, and are discussed in Section \ref{sec:org066df07}.

Consider the more general backup \(\Phi : [h_{\min}, h_{\max}] \times \mathbb{R} \to \mathbb{R}\). We call the backup \(\Phi\) \emph{stationary} if it is fixed independently of the system; that is, it does not depend on the time step, and depends on the state only through \(h(x)\). Further, we say \(\Phi\) is a \(\gamma\)-contraction with \(0 < \gamma < 1\) if \(|\Phi(\ell, v) - \Phi(\ell, w)| \le \gamma\,|v - w|\) for all \(\ell, v, w\). Given a system, \(V\) is defined as the bounded solution of

\[V(x) = \Phi(h(x), V(f(x))).\]

The only inputs to \(\Phi\) are the safety margin at the current state and the value at the successor, mirroring \(\mathcal{T}\). For a unique bounded solution to exist, it is sufficient that \(M = \sup_\ell |\Phi(\ell, 0)|/(1-\gamma)\) be finite, since the backup then maps bounded functions to bounded functions and is a \(\gamma\)-contraction in the sup norm. In the case of the DSBI, \(M\) is finite as \(h\) and \(c\) are bounded. When \(\Phi\) is a \(\gamma\)-contraction, \(V\) cannot distinguish states that have trajectories with identical safety margins for many steps, however differently they continue.

Say that \(y\) is a \emph{copy of \(x\) for \(T\) steps} if \(h(y_k) = h(x_k)\) for all \(k < T\). The two states may be on different systems.

\begin{lemma}[contractions are nearsighted]
Let \(V\) be the fixed point of a stationary \(\gamma\)-contraction. If \(y\) is a copy of \(x\) for \(T\) steps, then
\[|V(x) - V(y)| \;\le\; \gamma^T\,|V(x_T) - V(y_T)| \;\le\; 2M\gamma^T . \]
\label{orgb1c20b8}
\end{lemma}

\begin{proof}
Suppose \(T \ge 1\) (for \(T=0\), there is nothing to prove). Since \(y\) is a copy of \(x\), \(h(y) = h(x)\). So \(V(x) = \Phi(h(x), V(x_1))\) and \(V(y) = \Phi(h(x), V(y_1))\) differ only in the second argument of \(\Phi\). Because \(\Phi\) is a \(\gamma\)-contraction in its second argument,
\[|V(x) - V(y)| \;=\; \big|\Phi\big(h(x), V(x_1)\big) - \Phi\big(h(x), V(y_1)\big)\big| \;\le\; \gamma\,|V(x_1) - V(y_1)| . \]

The successors \(x_1\) and \(y_1\) are copies of each other for \(T - 1\) steps, so the same argument applies to them, and so on. After \(T\) steps,
\[|V(x) - V(y)| \;\le\; \gamma^T\,|V(x_T) - V(y_T)| . \]

Note that \(V\) is bounded by \(M\). Indeed, \(|V(x)| \le |\Phi(h(x), 0)| + \gamma|V(f(x))| \le (1-\gamma)M + \gamma\|V\|_\infty\) at every state, so \(\|V\|_\infty \le (1-\gamma)M + \gamma\|V\|_\infty\), which gives \(\|V\|_\infty \le M\). Therefore \(|V(x_T) - V(y_T)| \le 2M\).
\end{proof}

Suppose \(y\) copies \(x\) for \(T\) steps and then the two diverge. How large can \(T\) be for \(V\) to separate them by more than \(\delta\)? The size of \(T\) depends on the strength of the contraction, with smaller \(\gamma\) being more nearsighted, and the desired separation relative to the range of values.

\begin{theorem}[the separation horizon]
Let \(V\) be the fixed point of a stationary \(\gamma\)-contraction, let \(y\) be a copy of \(x\) for \(T\) steps, and let \(R = |V(x_T) - V(y_T)|\). If \(V\) separates \(x\) and \(y\) by more than \(\delta > 0\), that is \(|V(y) - V(x)| > \delta\), then
\[
T\,\ln(1/\gamma) \;<\; \ln(R/\delta) \;\le\; \ln(2M/\delta).
\]
\label{orgf8b7c87}
\end{theorem}

\begin{proof}
From Lemma \ref{orgb1c20b8} and the hypothesis,
\[
\delta \;<\; |V(y) - V(x)| \;\le\; \gamma^T R .
\]
In particular, \(R > 0\). If we divide both sides by \(R\) and take logarithms, we have \(\ln(\delta/R) < T\ln\gamma\). Negating both sides gives \(T\ln(1/\gamma) < \ln(R/\delta)\). Lemma \ref{orgb1c20b8} shows \(R \le 2M\), which gives the second inequality.
\end{proof}

Theorem \ref{orgf8b7c87} provides a limit on how well \(V\) can distinguish two trajectories that have the same safety now but diverge later. Because \(M\) depends only on \(\Phi\), we can compute the bound before training. One can then calculate the \emph{separation horizon} \(H_{\delta}\) for a given \(\gamma < 1\) and desired separation \(\delta\) as

\begin{equation}
\label{eq:sep-horizon}
H_{\delta} = \frac{\ln(2M/\delta)}{\ln(1/\gamma)}.
\end{equation}

In many cases \(2M \gg R\), so the bound is loose. However, the bound can be considerably tightened for the DSBI. By Proposition \ref{org3efad38}, \(V(x) \ge J_0(x) = h(x) \ge h_{\min}\) and every \(J_{\tau}(x)\) is a weighted average of the values of \(c\) and \(h\), so \(V(x) \le \max\{h_{\max}, \sup c\}\). Therefore, \(2M\) may be replaced by \(W = \max\{h_{\max}, \sup c\} - h_{\min}\).

Values known only up to a resolution \(\varepsilon > 0\), as is the case for fitted, thresholded, or finite-precision values, can tell two states \(x\) and \(y\) apart only if \(|V(x) - V(y)| > \varepsilon\). If \(y\) is a copy of \(x\) for \(T\) steps, then by Theorem \ref{orgf8b7c87} with \(\delta = \varepsilon\), they can be told apart only if \(T < H_{\varepsilon}\).
\section{The Trilemma}
\label{sec:org6dcaa0a}
A consequence of Theorem \ref{orgf8b7c87} is a limit on how deeply \(V\) can certify a state. Suppose that \(x\) is certified with depth \(\delta\): \(V(x) = -\delta\). For a copy \(y\) of \(x\) to be uncertified, we need \(V(y) > 0\), that is, \(V(y)-V(x) > \delta\). So once \(T \ge H_{\delta}\), every copy of \(x\) for \(T\) steps is certified even if it fails afterwards. The deeper \(V\) certifies the state, the shorter the separation horizon becomes.

Therefore, if \(V\) is sound on every system, it cannot certify any state with depth. That is, every certified state must have \(V = 0\). This can only be avoided by a backup that is not a stationary contraction or by restricting the class of systems studied, leading to a trilemma where a value can have at most two of: soundness on every system, depth, and a stationary contractive backup.

\begin{theorem}[the trilemma]
Let \(V\) be the fixed point of a stationary \(\gamma\)-contraction.
\begin{enumerate}
\item If \(V\) is sound on every system, then \(V \ge 0\) at every state of every system. That is, no state is certified with depth.
\item If \(V\) is also complete on every system, then \(V = 0\) on the safe set of every system, and \(0 < V(y) \le 2M\gamma^T\) at every state \(y\) that first fails at step \(T\).
\end{enumerate}
\label{orga4b7968}
\end{theorem}

\begin{proof}
\emph{1.} We argue by contradiction. Assume \(V\) is sound on every system, and \(V(x) = -\delta < 0\) for some state \(x\) of some system. For \(T \ge 0\), let \(z\) be the first state of the chain that has safety margins \(h(x_0), \dots, h(x_{T-1})\) followed by repeating \(h_{\max}\) forever. Then \(z\) is a copy of \(x\) for \(T\) steps. Since the safety margin of \(z\) at step \(T\) is \(h_{\max} > 0\), \(z\) is not safe, and applying soundness to \(z\) implies \(V(z) > 0\). Hence
\[
V(z) - V(x) \;>\; \delta .
\]
From Theorem \ref{orgf8b7c87}, \(T\ln(1/\gamma) < \ln(2M/\delta)\). Since \(T \ge 0\) was arbitrary and the right side is independent of \(T\), choosing \(T \ge \ln(2M/\delta)/\ln(1/\gamma)\) results in a contradiction. Thus \(V \ge 0\) at every state of every system.

\emph{2.} Assume further that \(V\) is complete on every system. For any safe state \(x\), we have \(V(x) \le 0\) from completeness and \(V(x) \ge 0\) from item 1. So \(V(x) = 0\).

Next, consider a state \(y\) whose first failure is at step \(T\), that is, \(h(y_j) \le 0\) for \(j < T\) and \(h(y_T) > 0\). The state \(y\) is not safe, so \(V(y) > 0\) by soundness. To show the upper bound, define \(x\) as the first state of the chain with safety margins \(h(y_0), \dots, h(y_{T-1})\) followed by repeating \(0\) forever. The safety margins of this chain are all non-positive. So \(x\) is safe, and \(V(x) = 0\) as shown above. As \(y\) is a copy of \(x\) for \(T\) steps, we can conclude \(V(y) = V(y) - V(x) \le 2M\gamma^T\) from Lemma \ref{orgb1c20b8}.
\end{proof}
\section{Existing Methods and the Trilemma}
\label{sec:org066df07}
A method can either accept the consequences of Theorem \ref{orga4b7968} or circumvent them by dropping one of the theorem's hypotheses.

\begin{description}
\item[{Accepting unsoundness.}] The backup presented by Fisac et al. with running payoff \(c = h\) and a discount \(\gamma < 1\) falsely certifies every doomed state that has safety margins no greater than \(-\delta\) for its first \(H_{\delta}\) steps and then fails \cite{fisac2019bridging}. This is a popular backup as it preserves depth on the safe set, and it is used widely, including in reachability-constrained RL \cite{yu2022reachability} and latent-space safety filters \cite{nakamura2025generalizing,seo2025uncertainty,agrawal2026anysafe}. A similar backup is presented by Akametalu et al. with a constant \(c = -L\) \cite{akametalu2024minimum}. This is negative on doomed states, so it follows that it also falsely certifies late failures. Discounted safety critics in safe RL learn a discounted probability of failure. This corresponds to the \(c = 0\) value for an indicator function of failure; however, they certify actions whose value is below a threshold \(\varepsilon\) \cite{thananjeyan2021recovery,srinivasan2020learning}. If \(\varepsilon\) is subtracted from the critic, the threshold becomes zero; this is equivalent to shifting the failure indicator by \(-\varepsilon\) with running payoff \(c = -\varepsilon\). This running payoff is similar to that of Akametalu et al. and certifies a certain failure at least \(\ln(1/\varepsilon)/\ln(1/\gamma)\) steps away. A practical mitigation for the resulting unsoundness is annealing \(\gamma\) toward one, which lengthens \(H_{\delta}\). As a whole, this backup is not stationary, but at each intermediate choice of \(\gamma\), Theorem \ref{orgf8b7c87} still holds. The behavior of intermediate iterates is left to future work.
\end{description}

\begin{description}
\item[{Accepting flatness.}] Alternatively, the running payoff \(c = 0\) meets the conditions of items 1 and 2 of Lemma \ref{orge706945}, \(c \le 0\) on \(\Omega\) and \(c \ge 0\) on \(D\), which makes the value exact for every \(\gamma\). Hence, by Theorem \ref{orga4b7968}, it is zero on all of the safe set, making its use as a safety filter difficult. This choice goes back to Xue et al. \cite{xue2018robust,xue2019robust,xue2022differential} and is also used by Chenevert et al. and El-Hajj et al. \cite{chenevert2026deep,elhajj2026reachability}.
\item[{Limiting the horizon.}] Theorem \ref{orga4b7968} only guarantees the existence of some system where a stationary contractive backup with depth is unsound. There may still be particular classes of systems where a backup has all three properties. This can be done by restricting the analysis to systems in which every doomed state fails within \(H\) steps. For example, Tan et al. use a discounted reward that is one for every safe step and terminate the episode on failure. They learn the value of this reward and certify states that surpass a threshold. However, any doomed state that fails sufficiently far in the future can pass this threshold, so they assume that every doomed state fails within a horizon \(H\) \cite{tan2023value}. On the other hand, DeepReach and ISAACS weaken their claim to safety for \(H\) steps and may certify states that fail after this horizon \cite{hsu2023isaacs,bansal2021deepreach}.
\item[{Using additional knowledge.}] The only inputs to the backup in Theorem \ref{orga4b7968} are the safety margin \(h(x)\) and successor value \(V(f(x))\). We can provide the backup additional knowledge to circumvent the trilemma's consequences. For instance, if we have a set \(K\), known a priori to be safe, we can design a running payoff that is negative on \(K\) and zero elsewhere. If \(K\) is indeed safe, this payoff satisfies items 1 and 2 of Lemma \ref{orge706945}, and states whose trajectories reach \(K\) may have depth. Hsu et al. use a discounted reach-avoid backup with this structure, but with a target set in place of \(K\). Because of an additional minimum with the target margin, the value can stop in the target set, and so this backup is not itself a solution of the DSBI \cite{hsu2021safety}. If the target set is known to be safe, this may certify safety with depth.
\item[{Dropping the contraction.}] If we pick \(\gamma \ge 1\), the backup ceases to be a contraction, so exactness and depth may be achieved on every system. This is the case in discrete-time exponential control barrier functions (DCBFs). Consider a DCBF \(B\) with decay rate \(0 < \kappa < 1\) \cite{agrawal2017discrete}. We can rearrange the DCBF condition \(B(f(x)) \ge (1 - \kappa)B(x)\) to \(B(x) \le B(f(x))/(1 - \kappa)\). This acts as an anti-discount \(\gamma = 1/(1 - \kappa) > 1\), under which \(V = -B\) satisfies \(V(x) \ge \gamma V(f(x))\), and hence the DSBI with \(c = 0\) when \(-B \ge h\). Control barrier-value functions in continuous time could be analyzed similarly \cite{choi2021robust}. A consequence of Theorem \ref{orga4b7968} is that CBF constraints cannot be contractive while maintaining soundness and depth. As such, they are typically externally imposed on the controller or computed on grids, rather than learned by TD. Another example of an undiscounted backup is the policy CBF presented in DGPPO \cite{zhang2025discrete}.
\end{description}
\section{Numerical Experiments}
\label{sec:org7deb26f}
We illustrate the trilemma's trade-offs with a simple numerical experiment. Consider a point mass at a distance \(d\) from a wall, moving toward it with speed \(v \ge 0\) in discrete time. Colliding with the wall is failure, so the mass follows the optimal policy of braking at its limit. The safety margin of the current state is \(h(d) = -\min\{d/60, 1\}\) for \(d > 0\) and \(h(d) = 1\) for \(d \le 0\). We compute the least solution of the DSBI exactly with backward recursion along the mass's trajectories to avoid introducing approximation error from learning.

\begin{figure}[htbp]
\centering
\includegraphics[width=\textwidth]{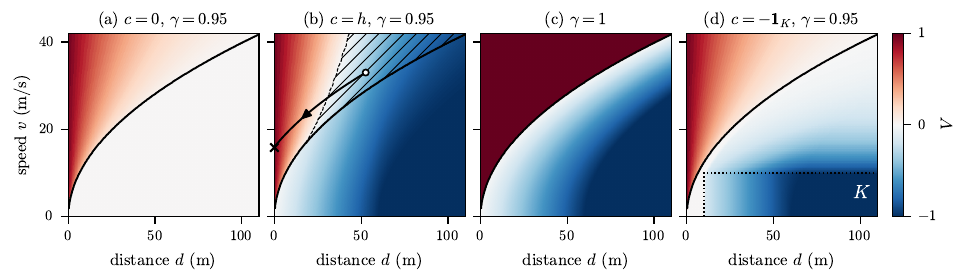}
\caption{\label{fig:org6cd7053}Least solutions of the DSBI are plotted for a braking point mass over distance and speed. The solid curve shows the true boundary of the safe set. (a) \(c=0\) is exact but has no depth. (b) \(c = h\) has depth but is not sound, certifying the hatched doomed states. A trajectory from one such doomed state is shown. (c) \(\gamma = 1\) is exact and has depth, but its backup is not a contraction. (d) \(c = -\mathbf{1}_K\), with a known safe set \(K\), is exact and has depth on states whose trajectories enter \(K\).}
\end{figure}

Figure \ref{fig:org6cd7053} shows the computed values of the least solution for this system for four running payoffs and discounts. All four values certify every safe state, that is, they are complete. For \(c = 0\), the value is exact but is zero on the whole safe set, which would provide a safety filter no gradient. With Fisac et al.'s running payoff \(c = h\), the value has depth but falsely certifies states that are doomed. The undiscounted value is exact and has depth, but would be difficult to learn with TD. The fourth running payoff is \(c = -\mathbf{1}_K\), which is \(-1\) if the state is in the set \(K\), a region known a priori to be safe, and \(0\) elsewhere. The resulting value is exact and the backup is a contraction. Additionally, it achieves depth, but only for states whose trajectories enter \(K\).

\section{Related Work}
\label{sec:org5aeb75d}
\emph{Optimal stopping.} Fisac et al. view \(\gamma\) as the probability of the episode continuing at each step \cite{fisac2019bridging}. Rao et al. expand upon this by using optimal stopping theory to derive the objective for a Bellman operator that optimizes task performance under safety constraints \cite{rao2026unified}. So et al. represent the value for \(c = h\) in continuous time as a supremum over times, which is analogous to a stopping problem \cite{so2024train}. Proposition \ref{org3efad38} builds on this work by writing the safety value itself as a stopping problem and interpreting the sign of the running payoff as providing conditions for soundness, completeness, and depth by Lemma \ref{orge706945}.

\emph{The discounted separation horizon.} In reinforcement learning theory, the \(\varepsilon\)-horizon shows that it is sufficient for one to plan to only a finite horizon. Kearns, Mansour, and Ng use the \(\varepsilon\)-horizon to justify truncating the discounted return at \(H = \log_\gamma(\varepsilon(1-\gamma)/R_{\max})\) steps, showing that no rewards after \(H\) steps can change the value by more than \(\varepsilon\) \cite{kearns2002sparse}. Conversely, Theorem \ref{orgf8b7c87} shows that a value with depth \(\delta\) necessarily certifies doomed copies that fail beyond \(H_{\delta}\). Trade-offs of this kind have been derived before, but as sufficient conditions for particular constructions, such as thresholded values of binary safety rewards \cite{tan2023value} and failure penalties \cite{thomas2021safe,massiani2023safe}.
\section{Conclusion}
\label{sec:orgff0eaa5}
Existing methods have observed the tension between soundness, depth, and a contractive backup. We formalize this as a trilemma and show that no cleverer choice of discount factor or stationary contractive backup can circumvent it, unless a hypothesis is relaxed, such as restricting to systems with a known failure horizon or using sets known a priori to be safe. Our analysis provides a tool for understanding the limitations of learned Hamilton--Jacobi reachability values and how to work around them. We also provide a method for tuning the discount factor depending on the horizon in which the system should be able to anticipate failures. Future work includes developing a theoretical understanding of non-stationary backups, such as annealing \(\gamma\) toward one.

\bibliographystyle{IEEEtran}
\bibliography{main}

\begin{thebibliography}{10}
\providecommand{\url}[1]{#1}
\csname url@samestyle\endcsname
\providecommand{\newblock}{\relax}
\providecommand{\bibinfo}[2]{#2}
\providecommand{\BIBentrySTDinterwordspacing}{\spaceskip=0pt\relax}
\providecommand{\BIBentryALTinterwordstretchfactor}{4}
\providecommand{\BIBentryALTinterwordspacing}{\spaceskip=\fontdimen2\font plus
\BIBentryALTinterwordstretchfactor\fontdimen3\font minus
  \fontdimen4\font\relax}
\providecommand{\BIBforeignlanguage}[2]{{%
\expandafter\ifx\csname l@#1\endcsname\relax
\typeout{** WARNING: IEEEtran.bst: No hyphenation pattern has been}%
\typeout{** loaded for the language `#1'. Using the pattern for}%
\typeout{** the default language instead.}%
\else
\language=\csname l@#1\endcsname
\fi
#2}}
\providecommand{\BIBdecl}{\relax}
\BIBdecl

\bibitem{bansal2017hamilton}
\BIBentryALTinterwordspacing
S.~Bansal, M.~Chen, S.~Herbert, and C.~J. Tomlin, ``{Hamilton}-{Jacobi}
  reachability: A brief overview and recent advances,'' in \emph{2017 IEEE 56th
  Annual Conference on Decision and Control (CDC)}, 2017, pp. 2242--2253.
  [Online]. Available: \url{https://arxiv.org/abs/1709.07523}
\BIBentrySTDinterwordspacing

\bibitem{margellos2011hamilton}
K.~Margellos and J.~Lygeros, ``{Hamilton-Jacobi} formulation for reach-avoid
  differential games,'' \emph{IEEE Transactions on Automatic Control}, vol.~56,
  no.~8, pp. 1849--1861, 2011.

\bibitem{fisac2015reach}
\BIBentryALTinterwordspacing
J.~F. Fisac, M.~Chen, C.~J. Tomlin, and S.~S. Sastry, ``Reach-avoid problems
  with time-varying dynamics, targets and constraints,'' in \emph{Proceedings
  of the 18th International Conference on Hybrid Systems: Computation and
  Control}, 2015, pp. 11--20. [Online]. Available:
  \url{https://arxiv.org/abs/1410.6445}
\BIBentrySTDinterwordspacing

\bibitem{fisac2019bridging}
J.~F. Fisac, N.~F. Lugovoy, V.~Rubies-Royo, S.~Ghosh, and C.~J. Tomlin,
  ``Bridging hamilton-jacobi safety analysis and reinforcement learning,'' in
  \emph{2019 International Conference on Robotics and Automation (ICRA)}, 2019,
  pp. 8550--8556.

\bibitem{hsu2024safety}
\BIBentryALTinterwordspacing
K.-C. Hsu, H.~Hu, and J.~F. Fisac, ``The safety filter: A unified view of
  safety-critical control in autonomous systems,'' \emph{Annual Review of
  Control, Robotics, and Autonomous Systems}, vol.~7, no.~1, pp. 47--72, 2024.
  [Online]. Available: \url{https://arxiv.org/abs/2309.05837}
\BIBentrySTDinterwordspacing

\bibitem{nakamura2025train}
\BIBentryALTinterwordspacing
K.~Nakamura, A.~L. Bishop, S.~Man, A.~M. Johnson, Z.~Manchester, and A.~Bajcsy,
  ``How to train your latent control barrier function: Smooth safety filtering
  under hard-to-model constraints,'' 2025. [Online]. Available:
  \url{https://arxiv.org/abs/2511.18606}
\BIBentrySTDinterwordspacing

\bibitem{hsu2023isaacs}
\BIBentryALTinterwordspacing
K.-C. Hsu, D.~P. Nguyen, and J.~F. Fisac, ``{ISAACS}: Iterative soft
  adversarial actor-critic for safety,'' in \emph{Proceedings of the 5th Annual
  Learning for Dynamics and Control Conference (L4DC)}, ser. Proceedings of
  Machine Learning Research, vol. 211, 2023, pp. 90--103. [Online]. Available:
  \url{https://arxiv.org/abs/2212.03228}
\BIBentrySTDinterwordspacing

\bibitem{bansal2021deepreach}
\BIBentryALTinterwordspacing
S.~Bansal and C.~Tomlin, ``{DeepReach}: A deep learning approach to
  high-dimensional reachability,'' in \emph{2021 IEEE International Conference
  on Robotics and Automation (ICRA)}, 2021, pp. 1817--1824. [Online].
  Available: \url{https://arxiv.org/abs/2011.02082}
\BIBentrySTDinterwordspacing

\bibitem{ganai2024hamilton}
M.~Ganai, S.~Gao, and S.~L. Herbert, ``Hamilton-jacobi reachability in
  reinforcement learning: A survey,'' \emph{IEEE Open Journal of Control
  Systems}, vol.~3, pp. 310--324, 2024.

\bibitem{xue2022differential}
B.~Xue, Q.~Wang, N.~Zhan, M.~Fr{\"a}nzle, and S.~Feng, ``Differential games
  based on invariant sets generation,'' in \emph{Proceedings of the 2022
  American Control Conference (ACC)}.\hskip 1em plus 0.5em minus 0.4em\relax
  IEEE, 2022, pp. 1285--1292.

\bibitem{chenevert2026deep}
\BIBentryALTinterwordspacing
G.~Chenevert, J.~Li, A.~Kannan, S.~Bae, and D.~Lee, ``Deep reinforcement
  learning for reach-avoid-stay problems,'' in \emph{2026 IEEE International
  Conference on Robotics and Automation (ICRA)}, 2026, pp. 22\,245--22\,252.
  [Online]. Available: \url{https://arxiv.org/abs/2410.02898}
\BIBentrySTDinterwordspacing

\bibitem{elhajj2026reachability}
\BIBentryALTinterwordspacing
I.~El-Hajj, P.~Solanki, J.~van Beers, C.~de~Visser, and E.-J. van Kampen,
  ``Reachability-preserving {Bellman} operator for the discounted reach-cost
  value function: Uniting {Hamilton}-{Jacobi} reachability and reinforcement
  learning,'' 2026. [Online]. Available: \url{https://arxiv.org/abs/2607.07893}
\BIBentrySTDinterwordspacing

\bibitem{choi2023forward}
\BIBentryALTinterwordspacing
J.~J. Choi, D.~Lee, B.~Li, J.~P. How, K.~Sreenath, S.~L. Herbert, and C.~J.
  Tomlin, ``A forward reachability perspective on control barrier functions and
  discount factors in reachability analysis,'' 2023. [Online]. Available:
  \url{https://arxiv.org/abs/2310.17180}
\BIBentrySTDinterwordspacing

\bibitem{hsu2021safety}
\BIBentryALTinterwordspacing
K.-C. Hsu, V.~Rubies-Royo, C.~J. Tomlin, and J.~F. Fisac, ``Safety and liveness
  guarantees through reach-avoid reinforcement learning,'' in \emph{Robotics:
  Science and Systems XVII}, 2021. [Online]. Available:
  \url{https://arxiv.org/abs/2112.12288}
\BIBentrySTDinterwordspacing

\bibitem{choi2021robust}
\BIBentryALTinterwordspacing
J.~J. Choi, D.~Lee, K.~Sreenath, C.~J. Tomlin, and S.~L. Herbert, ``Robust
  control barrier-value functions for safety-critical control,'' in \emph{2021
  60th IEEE Conference on Decision and Control (CDC)}, 2021, pp. 6814--6821.
  [Online]. Available: \url{https://arxiv.org/abs/2104.02808}
\BIBentrySTDinterwordspacing

\bibitem{tan2023value}
D.~C.~H. Tan, R.~McCarthy, F.~Acero, A.~M. Delfaki, Z.~Li, and D.~Kanoulas,
  ``Safe value functions: Learned critics as hard safety constraints,'' in
  \emph{2024 IEEE 20th International Conference on Automation Science and
  Engineering (CASE)}, 2024, pp. 2441--2448.

\bibitem{li2026solving}
\BIBentryALTinterwordspacing
B.~Li, Z.~Gong, and S.~Herbert, ``Solving reach- and stabilize-avoid problems
  using discounted reachability,'' \emph{IEEE Transactions on Automatic
  Control}, vol.~71, no.~11, pp. 7064--7079, 2026. [Online]. Available:
  \url{https://arxiv.org/abs/2505.09067}
\BIBentrySTDinterwordspacing

\bibitem{yu2022reachability}
\BIBentryALTinterwordspacing
D.~Yu, H.~Ma, S.~E. Li, and J.~Chen, ``Reachability constrained reinforcement
  learning,'' in \emph{Proceedings of the 39th International Conference on
  Machine Learning}, ser. Proceedings of Machine Learning Research, vol.
  162.\hskip 1em plus 0.5em minus 0.4em\relax PMLR, 2022, pp. 25\,636--25\,655.
  [Online]. Available: \url{https://arxiv.org/abs/2205.07536}
\BIBentrySTDinterwordspacing

\bibitem{seo2025uncertainty}
\BIBentryALTinterwordspacing
J.~Seo, K.~Nakamura, and A.~Bajcsy, ``Uncertainty-aware latent safety filters
  for avoiding out-of-distribution failures,'' in \emph{Proceedings of The 9th
  Conference on Robot Learning}, ser. Proceedings of Machine Learning Research,
  vol. 305.\hskip 1em plus 0.5em minus 0.4em\relax PMLR, 2025, pp. 4442--4472.
  [Online]. Available: \url{https://proceedings.mlr.press/v305/seo25a.html}
\BIBentrySTDinterwordspacing

\bibitem{akametalu2024minimum}
\BIBentryALTinterwordspacing
A.~K. Akametalu, S.~Ghosh, J.~F. Fisac, V.~Rubies-Royo, and C.~J. Tomlin, ``A
  minimum discounted reward {Hamilton}-{Jacobi} formulation for computing
  reachable sets,'' \emph{IEEE Transactions on Automatic Control}, vol.~69,
  no.~2, pp. 1097--1103, 2024. [Online]. Available:
  \url{https://arxiv.org/abs/1809.00706}
\BIBentrySTDinterwordspacing

\bibitem{xue2018robust}
B.~Xue and N.~Zhan, ``Robust invariant sets computation for discrete-time
  perturbed nonlinear systems,'' \emph{IEEE Transactions on Automatic Control},
  vol.~67, no.~2, pp. 1053--1060, 2022.

\bibitem{xue2019robust}
B.~Xue, Q.~Wang, N.~Zhan, and M.~Fr{\"a}nzle, ``Robust invariant sets
  generation for state-constrained perturbed polynomial systems,'' in
  \emph{Proceedings of the 22nd ACM International Conference on Hybrid Systems:
  Computation and Control (HSCC '19)}.\hskip 1em plus 0.5em minus 0.4em\relax
  ACM, 2019, pp. 128--137.

\bibitem{agrawal2017discrete}
A.~Agrawal and K.~Sreenath, ``Discrete control barrier functions for
  safety-critical control of discrete systems with application to bipedal robot
  navigation,'' in \emph{Robotics: Science and Systems XIII}.\hskip 1em plus
  0.5em minus 0.4em\relax Robotics: Science and Systems Foundation, 2017.

\bibitem{peskir2006optimal}
G.~Peskir and A.~N. Shiryaev, \emph{Optimal Stopping and Free-Boundary
  Problems}, ser. Lectures in Mathematics ETH Z{\"u}rich.\hskip 1em plus 0.5em
  minus 0.4em\relax Basel: Birkh{\"a}user, 2006.

\bibitem{tsitsiklis1999optimal}
J.~N. Tsitsiklis and B.~Van~Roy, ``Optimal stopping of {Markov} processes:
  {Hilbert} space theory, approximation algorithms, and an application to
  pricing high-dimensional financial derivatives,'' \emph{IEEE Transactions on
  Automatic Control}, vol.~44, no.~10, pp. 1840--1851, 1999.

\bibitem{nakamura2025generalizing}
\BIBentryALTinterwordspacing
K.~Nakamura, L.~Peters, and A.~Bajcsy, ``Generalizing safety beyond
  collision-avoidance via latent-space reachability analysis,'' in
  \emph{Robotics: Science and Systems XXI}, 2025. [Online]. Available:
  \url{https://arxiv.org/abs/2502.00935}
\BIBentrySTDinterwordspacing

\bibitem{agrawal2026anysafe}
\BIBentryALTinterwordspacing
S.~Agrawal, J.~Seo, K.~Nakamura, R.~Tian, and A.~Bajcsy, ``{AnySafe}: Adapting
  latent safety filters at runtime via safety constraint parameterization in
  the latent space,'' in \emph{2026 IEEE International Conference on Robotics
  and Automation (ICRA)}, 2026, pp. 13\,622--13\,629. [Online]. Available:
  \url{https://arxiv.org/abs/2509.19555}
\BIBentrySTDinterwordspacing

\bibitem{thananjeyan2021recovery}
B.~Thananjeyan, A.~Balakrishna, S.~Nair, M.~Luo, K.~Srinivasan, M.~Hwang, J.~E.
  Gonzalez, J.~Ibarz, C.~Finn, and K.~Goldberg, ``Recovery {RL}: Safe
  reinforcement learning with learned recovery zones,'' \emph{IEEE Robotics and
  Automation Letters}, vol.~6, no.~3, pp. 4915--4922, 2021.

\bibitem{srinivasan2020learning}
K.~Srinivasan, B.~Eysenbach, S.~Ha, J.~Tan, and C.~Finn, ``Learning to be safe:
  Deep {RL} with a safety critic,'' 2020.

\bibitem{zhang2025discrete}
\BIBentryALTinterwordspacing
S.~Zhang, O.~So, M.~Black, and C.~Fan, ``Discrete gcbf proximal policy
  optimization for multi-agent safe optimal control,'' in \emph{International
  Conference on Learning Representations}, Y.~Yue, A.~Garg, N.~Peng, F.~Sha,
  and R.~Yu, Eds., vol. 2025, 2025, pp. 70\,839--70\,869. [Online]. Available:
  \url{https://proceedings.iclr.cc/paper_files/paper/2025/file/b0916c29bc32d57e2c86a63e8f2df9f2-Paper-Conference.pdf}
\BIBentrySTDinterwordspacing

\bibitem{rao2026unified}
\BIBentryALTinterwordspacing
N.~A. Rao, R.~K. Jayanth, B.~Eysenbach, and J.~F. Fisac, ``A unified {Bellman}
  operator for safety-critical reinforcement learning,'' 2026. [Online].
  Available: \url{https://arxiv.org/abs/2610.12420}
\BIBentrySTDinterwordspacing

\bibitem{so2024train}
\BIBentryALTinterwordspacing
O.~So, Z.~Serlin, M.~Mann, J.~Gonzales, K.~Rutledge, N.~Roy, and C.~Fan, ``How
  to train your neural control barrier function: Learning safety filters for
  complex input-constrained systems,'' in \emph{2024 IEEE International
  Conference on Robotics and Automation (ICRA)}, 2024, pp. 11\,532--11\,539.
  [Online]. Available: \url{https://arxiv.org/abs/2310.15478}
\BIBentrySTDinterwordspacing

\bibitem{kearns2002sparse}
M.~Kearns, Y.~Mansour, and A.~Y. Ng, ``A sparse sampling algorithm for
  near-optimal planning in large {Markov} decision processes,'' \emph{Machine
  Learning}, vol.~49, no. 2--3, pp. 193--208, 2002.

\bibitem{thomas2021safe}
\BIBentryALTinterwordspacing
G.~Thomas, Y.~Luo, and T.~Ma, ``Safe reinforcement learning by imagining the
  near future,'' in \emph{Advances in Neural Information Processing Systems
  (NeurIPS)}, vol.~34, 2021, pp. 13\,859--13\,869. [Online]. Available:
  \url{https://arxiv.org/abs/2202.07789}
\BIBentrySTDinterwordspacing

\bibitem{massiani2023safe}
\BIBentryALTinterwordspacing
P.-F. Massiani, S.~Heim, F.~Solowjow, and S.~Trimpe, ``Safe value functions,''
  \emph{IEEE Transactions on Automatic Control}, vol.~68, no.~5, pp.
  2743--2757, 2023. [Online]. Available: \url{https://arxiv.org/abs/2105.12204}
\BIBentrySTDinterwordspacing

\end{thebibliography}
\end{document}